\documentclass[cameraready]{Interspeech}
\usepackage{multirow}
\usepackage{pifont}
\newcommand{\cmark}{\checkmark}
\newcommand{\xmark}{\ding{55}}

\title{Listen, Then Resynthesize: Streaming Target Speaker Extraction with Target-Aware Semantic Conditioning}

\author[affiliation={1,2}]{Xu}{Li}
\author[affiliation={2}]{Yanglin}{Zhang}
\author[affiliation={2}]{Mingdong}{Yu}
\author[affiliation={1,2}, correspondingauthor]{Zhizheng}{Wu}
\address{
    $^1$ The Chinese University of Hong Kong, Shenzhen, China \\
    $^2$ Amphion Technology Co., Ltd., China
}
\email{}


\begin{document}
\makeatletter\immediate\write\@auxout{\string\citation{IEEEexample:BSTcontrol}}\makeatother

\maketitle

\begin{abstract}
Generative models have advanced target speaker extraction (TSE), but most condition on the entire input speech and are unsuitable for streaming. With limited context, existing streaming TSE models lose intelligibility and perceptual quality as the chunk shrinks. We propose a streaming generative TSE architecture that integrates target-speaker automatic speech recognition (TS-ASR) to provide reliable semantic conditioning. A TS-ASR model transcribes the target speaker chunk by chunk, and a codec language model generates the target speech frame by frame from the recognized text, target-aware semantic features of the TS-ASR model, and mixture codec tokens. A single model supports chunk sizes from 80 ms to 2 s and offline inference. On Libri2Mix, it outperforms prior streaming generative TSE in intelligibility at every chunk size, with perceptual quality comparable to offline generative models, and runs in real time with low first-packet latency on one GPU. Our code and models are available at \url{https://github.com/AmphionTeam/Listen-Then-Resynthesize}.
\end{abstract}

\section{Introduction}

Target speaker extraction (TSE) recovers a designated speaker from a mixture using auxiliary information, such as an enrollment utterance~\cite{zmolikova2023overview}. This setting is useful for voice communication and speech interfaces in which overlapping speakers interfere with the desired signal. Unlike blind separation, TSE specifies which speaker to retain. For an interactive application, target selection must also work with incomplete observations. The system should begin emitting speech before the input speech ends while preserving its content and speaker identity. This requirement makes the relationship between available acoustic context and output quality central to streaming TSE.

Discriminative systems estimate a mask or directly reconstruct the target waveform, using the enrollment to guide extraction~\cite{wang2024wesep}. Early systems condition a separation network on the target speaker, either by adapting a mask estimator to that speaker~\cite{zmolikova2019speakerbeam} or by feeding it an embedding from a speaker verification network~\cite{wang2019voicefilter}. Building on time-domain blind separation~\cite{luo2019convtasnet,subakan2021sepformer}, later systems extract the target directly from the waveform~\cite{xu2020spex,ge2020spexplus}, and recent ones attend to the enrollment itself without a pretrained speaker encoder~\cite{zeng2023sefnet,zeng2025usef}. Because these systems reshape the observed mixture, they can leave processing artifacts and struggle to restore target components that the interference has masked.

Generative approaches instead model the target speech distribution conditioned on the mixture and enrollment, a direction that has also advanced speech enhancement and restoration~\cite{wang2025metis,zhang2025anyenhance,zhang2026mmpa,shen2026aurase}. Score-based diffusion~\cite{richter2023sgmse} and flow matching~\cite{lipman2023flow} offer continuous formulations, while self-supervised units and neural audio codecs~\cite{hsu2021hubert,zeghidour2022soundstream,kumar2023dac} turn speech into discrete sequences, so that enhancement and separation can be cast as token prediction with a language model~\cite{erdogan2023tokensplit,wang2024selm,wang2024speechx,yao2025gense,kang2025llase}. Generative TSE methods include diffusion-based~\cite{kamo2023diffusiontse,wang2025solospeech} and flow-based systems~\cite{navon2025flowtse} and models that generate discrete speech tokens. TSELM~\cite{tang2024tselm} explores discrete tokens and language models; LauraTSE~\cite{tang2025lauratse} predicts coarse codec representations and refines their acoustic detail; GenTSE~\cite{li2025gentse} separates semantic and acoustic token generation; SoloSpeech~\cite{wang2025solospeech} extracts the target in the latent space of an audio compressor with a diffusion model and refines the decoded speech with a corrector. These works motivate exploiting learned speech priors and suggest modeling semantic content and acoustic detail separately.

Efficient generation over the entire input speech does not by itself provide streaming operation. A streaming system must restrict future context throughout feature extraction, recognition, generation, and waveform decoding. Discriminative TSE already runs in streaming mode with causal and lightweight extractors, for instance to clean the input of on-device speech recognition~\cite{wang2020voicefilterlite} or with state-space models in real time~\cite{sato2024speakerbeamss}, whereas streaming generative TSE has received far less attention. Simply shortening the available input can create a mismatch with training and change the information available for selecting the target speaker~\cite{peng2026startse}. StarTSE~\cite{peng2026startse} addresses this problem by interleaving mixture and output chunks in an autoregressive system and using historical context for acoustic refinement. Its results establish an important streaming baseline. Peng et al.~\cite{peng2026dpo} study the trade-off between perceptual quality and intelligibility in streaming generative TSE. They fine-tune a streaming model with direct preference optimization~\cite{rafailov2023dpo}, using sampled outputs ranked by their WavLM similarity to the clean target as preference pairs, which lowers the WER at a 560-ms chunk size while perceptual quality is preserved.

We investigate this problem through target-speaker automatic speech recognition (TS-ASR) followed by conditional speech generation. Pretrained ASR and text-to-speech (TTS) models offer useful starting points for these two components.

TS-ASR transcribes the speech of an enrolled target speaker in multi-talker audio while ignoring the interfering speakers. Early systems adapt the acoustic model to the target speaker through an adaptation layer driven by the enrollment~\cite{delcroix2018speakerbeam}, and neural transducers later brought TS-ASR to streaming operation~\cite{moriya2022streaming}. Several lightweight speaker embedding extractors make the enrollment conditioning more robust~\cite{seong2025enhancing}, and joint modeling with target-speaker activity detection stabilizes training~\cite{maeda2025joint}. Recent systems also build on large pretrained recognizers. Diarization outputs turn Whisper into a target-speaker recognizer~\cite{polok2025whisper}, LLM-based recognizers acquire the target-speaker ability through a speaker-aware speech encoder~\cite{kim2026tsllm}, and chain-of-thought reasoning improves them further~\cite{zhang2025thinking,xiaomi2026cocktail}. Streaming recognizers can also be trained with varying chunk sizes so that one model serves several latencies~\cite{yao2021wenet}, and decoder-only recognizers can run in streaming mode as well~\cite{tsunoo2024decoderonly}. Unlike TSE, TS-ASR does not reconstruct the waveform, yet to transcribe only the target speaker its intermediate features must already single out the target in the mixture, so they describe what the target says rather than the mixture as a whole. TS-ASR is therefore a natural source of semantic conditioning for target speech generation.

For generation, codec language models synthesize natural speech from text or semantic tokens and reproduce an unseen voice from a short prompt~\cite{borsos2023audiolm,chen2025valle}. The generator must know what the target says at each moment, and in streaming the recognized transcript provides this only coarsely, since it becomes available after a chunk is recognized, is not aligned with the output frames, and is least reliable for short chunks. Mixture codec tokens are frame-aligned, but include the interfering speaker as well. Intermediate states of an enrollment-conditioned recognizer combine both properties, as they are computed frame by frame from the mixture while the recognizer is trained to transcribe the target speaker. We therefore use them as target-aware semantic features.

Our method passes these features, together with text and mixture codec tokens, to a codec language model. The recognizer uses an enrollment-conditioned block-causal encoder and interleaves audio chunks with their text outputs. The generator receives both the encoder output and an intermediate state of the recognizer's large language model (LLM) at each audio position. Text becomes available through a queue after recognition of the current chunk. The recognition--generation split follows established speech-model architectures~\cite{xu2025qwen25omni}; our focus is its adaptation to TSE through target-aware semantic conditioning and restricted audio context. Timbre and other acoustic detail are left to the enrollment prompt, the mixture codec tokens, and the generator's pretrained speech prior.

Our contributions are:
\begin{itemize}
    \item a streaming generative TSE architecture in which a chunk-wise TS-ASR model passes its text and target-aware semantic features to a codec language model. It achieves better intelligibility than prior streaming generative TSE at every chunk size, and its perceptual quality barely degrades as the chunk shrinks, remaining comparable to offline generative models;
    \item a single model covering six streaming chunk sizes from 80 ms to 2 s and offline operation, with low first-packet latency and real-time inference at every chunk size on one GPU.
\end{itemize}

\section{Proposed method}

\begin{figure*}[t]
  \centering
  \includegraphics[width=\textwidth]{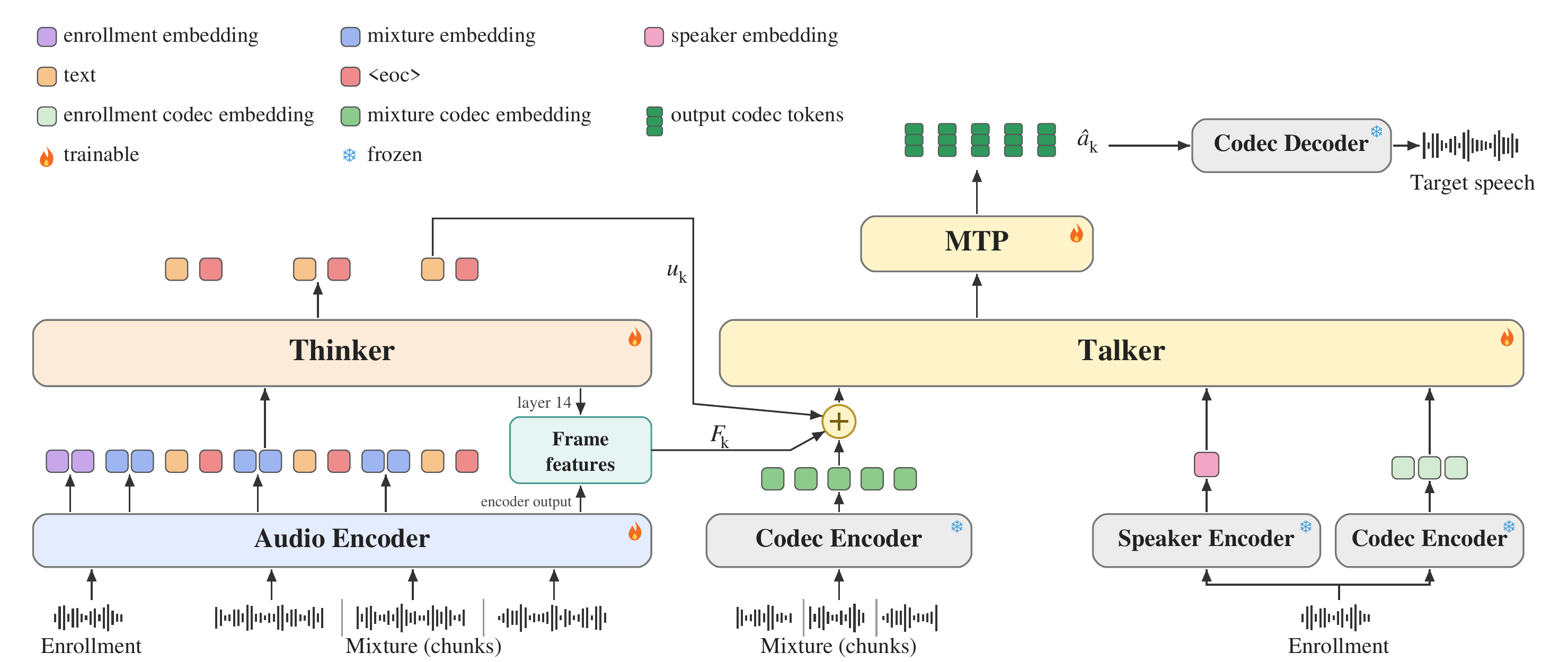}
  \caption{Overall architecture. Left: the audio encoder encodes the enrollment and the mixture chunks, and the thinker generates each chunk's text and an end-of-chunk token $\langle\mathrm{eoc}\rangle$. The target-aware semantic features $F_k$ combine the encoder output and thinker layer 14 at the mixture positions. Right: the talker's input for frame $k$ is the sum ($+$) of $F_k$, the text embedding of the queued token $u_k$ together with its hidden state, the mixture codec embedding, and the previous output frame $\hat a_{k-1}$, whose autoregressive path is not drawn. The talker input starts with the speaker embedding and the codec embeddings of the enrollment. The talker predicts the first codebook and its multi-token prediction (MTP) module the remaining ones.}
  \label{fig:arch}
\end{figure*}

We refer to the recognizer and generator as the thinker and talker in Figure~\ref{fig:arch}. The mixture arrives in chunks of $C$ frames, each spanning 80 ms, and the thinker additionally reads $L$ lookahead frames beyond each chunk. The chunk size we report, $(C+L)\times80$ ms, includes this lookahead. The six chunk sizes of 80, 160, 400, 560, 800 and 2000 ms use $(C,L)=(1,0)$, $(1,1)$, $(3,2)$, $(5,2)$, $(8,2)$ and $(23,2)$, respectively. Offline operation uses one chunk for the entire input speech, without lookahead. Recognizer audio tokens and codec frames both occur at 12.5 Hz, allowing feature $F_k$ and mixture codec tokens $m_k$ to condition output frame $k$.

\begin{table*}[t]
  \caption{Results on Libri2Mix. In the ``Category'' column, ``G'' denotes generative and ``D'' discriminative models. Bold marks the best streaming result at each chunk size. Results of StarTSE and Peng et al. are as reported in~\cite{peng2026startse,peng2026dpo}, where -- marks unreported metrics. dWER and WER use different references, as defined in Section~\ref{sec:metrics}; $\uparrow$/$\downarrow$ indicate higher/lower is better. $^\ast$Results of models reproduced by us, scored with the same pipeline as ours. $^\dagger$LauraTSE-streaming uses 2-s steps but reads 4 s for its first step.}
  \label{tab:main}
  \centering
  \footnotesize
  \setlength{\tabcolsep}{2.0pt}
  \begin{tabular}{cccccccccccc}
    \toprule
    \multirow{2}{*}{\textbf{System}} & \multirow{2}{*}{\textbf{Category}} & \multirow{2}{*}{\textbf{Chunk Size}} & \multicolumn{3}{c}{\textbf{DNSMOS} $\uparrow$} & \multirow{2}{*}{\textbf{NISQA} $\uparrow$} & \multirow{2}{*}{\textbf{SpeechBERT} $\uparrow$} & \multirow{2}{*}{\textbf{dWER} (\%) $\downarrow$} & \multirow{2}{*}{\textbf{WER} (\%) $\downarrow$} & \multicolumn{2}{c}{\textbf{SIM} $\uparrow$} \\
    \cmidrule(lr){4-6}\cmidrule(lr){11-12}
    & & & SIG & BAK & OVL & & & & & WavLM & WeSpeaker \\
    \midrule
    WeSep~\cite{wang2024wesep}$^\ast$ & D & offline & 3.486 & 3.838 & 3.118 & 3.892 & 0.895 & 4.2 & 7.2 & 0.981 & 0.946  \\
    \midrule
    TSELM-L~\cite{tang2024tselm}$^\ast$ & G & offline & 3.496 & 4.048 & 3.221 & 3.984 & 0.795 & 16.3 & 17.2 & 0.884 & 0.621  \\
    \midrule
    LauraTSE~\cite{tang2025lauratse}$^\ast$ & G & offline & 3.600 & 4.066 & 3.320 & 4.276 & 0.906 & 6.0 & 8.2 & 0.973 & 0.874  \\
    LauraTSE-streaming$^\ast$ & G & 2000 ms$^\dagger$ & 3.586 & 4.045 & 3.298 & \textbf{4.218} & 0.895 & 7.0 & 9.3 & \textbf{0.972} & 0.872  \\
    \midrule
    SoloSpeech~\cite{wang2025solospeech}$^\ast$ & G & offline & 3.550 & 4.091 & 3.290 & 4.401 & 0.885 & 6.8 & 9.4 & 0.976 & 0.934  \\
    \midrule
    \multirow{6}{*}{StarTSE~\cite{peng2026startse}} & \multirow{6}{*}{G} & 80 ms & 3.025 & 1.898 & 1.896 & 1.295 & 0.692 & -- & 30.0 & 0.918 & 0.738  \\
      &  & 160 ms & 3.317 & 2.697 & 2.434 & 1.876 & 0.762 & -- & 22.9 & 0.941 & 0.797  \\
      &  & 400 ms & 3.490 & 3.606 & 3.010 & 2.891 & 0.830 & -- & 15.2 & 0.958 & 0.840  \\
      &  & 560 ms & 3.535 & 3.752 & 3.117 & 3.283 & 0.847 & -- & 13.8 & 0.959 & 0.847  \\
      &  & 800 ms & 3.559 & 3.923 & 3.222 & 3.593 & 0.863 & -- & 13.3 & 0.961 & 0.847  \\
      &  & 2000 ms & 3.576 & 3.972 & 3.263 & 3.989 & 0.889 & -- & 9.9 & 0.970 & 0.863  \\
    \midrule
    Peng et al.~\cite{peng2026dpo} & G & 560 ms & 3.491 & 3.837 & 3.122 & -- & -- & -- & 12.3 & 0.965 & 0.853  \\
    \midrule
    \multirow{7}{*}{Ours} & \multirow{7}{*}{G} & 80 ms & \textbf{3.602} & \textbf{4.064} & \textbf{3.308} & \textbf{4.080} & \textbf{0.852} & \textbf{22.6} & \textbf{24.8} & \textbf{0.965} & \textbf{0.858}  \\
      &  & 160 ms & \textbf{3.610} & \textbf{4.074} & \textbf{3.320} & \textbf{4.123} & \textbf{0.905} & \textbf{9.5} & \textbf{12.0} & \textbf{0.971} & \textbf{0.871}  \\
      &  & 400 ms & \textbf{3.615} & \textbf{4.080} & \textbf{3.327} & \textbf{4.127} & \textbf{0.916} & \textbf{7.0} & \textbf{9.8} & \textbf{0.972} & \textbf{0.874}  \\
      &  & 560 ms & \textbf{3.614} & \textbf{4.081} & \textbf{3.327} & \textbf{4.130} & \textbf{0.918} & \textbf{6.5} & \textbf{9.1} & \textbf{0.972} & \textbf{0.875}  \\
      &  & 800 ms & \textbf{3.614} & \textbf{4.081} & \textbf{3.327} & \textbf{4.139} & \textbf{0.920} & \textbf{5.8} & \textbf{8.6} & \textbf{0.972} & \textbf{0.874}  \\
      &  & 2000 ms & \textbf{3.615} & \textbf{4.081} & \textbf{3.328} & 4.141 & \textbf{0.925} & \textbf{4.5} & \textbf{7.3} & \textbf{0.972} & \textbf{0.876}  \\
     & & offline & 3.615 & 4.085 & 3.330 & 4.135 & 0.927 & 4.0 & 6.7 & 0.973 & 0.876  \\
    \bottomrule
  \end{tabular}
\end{table*}

\subsection{Thinker}

The thinker, a chunk-wise TS-ASR model initialized from a pretrained ASR model, transcribes only the target speaker.

\textbf{Chunked front-end.} Log-mel normalization uses running rather than utterance-level statistics, and the convolutional front-end runs per chunk with a short left context and the $L$ lookahead frames. All subsequent computations use the current chunk, its lookahead, and cached history.

\textbf{Enrollment-conditioned encoder.} The first 5 s of the enrollment and the mixture tokens form one encoder sequence, with a learned segment vector added to the enrollment. With $\mathrm{ch}(i)$ the chunk of an enrollment or mixture token $i$ and the enrollment as chunk $-1$, let $\mathcal{C}_c$ be the mixture tokens of chunk $c$. Each chunk $c\ge0$ is given a right context $R_c$, a copy of the first $L$ mixture tokens after the chunk. The self-attention mask is
\begin{equation}
M_{ij}=\begin{cases}\mathbf{1}[\mathrm{ch}(j)=-1], & \mathrm{ch}(i)=-1,\\ \mathbf{1}[\mathrm{ch}(j)\le c]+\mathbf{1}[j\in R_c], & i\in\mathcal{C}_c\cup R_c,\end{cases}
\end{equation}
where $M_{ij}=1$ lets token $i$ attend to token $j$, so a mixture token sees the enrollment, its own chunk, all earlier chunks and the lookahead of its chunk. The outputs at $R_c$ are discarded, and no token attends to the right context of another chunk. The copies $R_c$ are appended after the mixture tokens and carry the positional encodings of the tokens they copy. Because the real tokens of chunk $c+1$ never attend to $R_c$, every encoder output equals what a chunk-wise streaming encoder computes, so training on complete inputs with this mask matches incremental inference exactly. The encoder output is $h^{\mathrm{enc}}$.

\textbf{Interleaved LLM.} After a prompt containing the enrollment tokens, the LLM reads the audio tokens of a chunk, generates that chunk's text, and then generates an end-of-chunk token $\langle\mathrm{eoc}\rangle$. For training, the transcript is split into chunks with word-level timestamps from the Qwen3 forced aligner~\cite{shi2026qwen3asr}, and a word $w$ ending at $t_w$ is assigned to chunk $\lfloor k_w/C\rfloor$, where
\begin{equation}
k_w=\min\bigl(T-1,\ \lceil t_w/80\,\mathrm{ms}\rceil-1+d\bigr),
\end{equation}
with a delay of $d=1$ token and $T$ mixture tokens. The loss $\mathcal{L}_{\mathrm{asr}}$ is teacher-forced cross-entropy over the text tokens and the control tokens. At inference the LLM decodes greedily until $\langle\mathrm{eoc}\rangle$ on an append-only key-value cache.

\textbf{Outputs for the talker.} The frame-level target-aware semantic features are
\begin{equation}
F_k=\bigl[\,h^{\mathrm{enc}}_k\,;\,h^{\mathrm{llm},14}_k\,\bigr]\in\mathbb{R}^{2048},
\end{equation}
where $h^{\mathrm{llm},14}$ is thinker layer 14 at the mixture positions. Each component has dimension 1024. Each generated text token also carries the final-layer hidden state $h^{\mathrm{txt}}$ that predicted it.

\subsection{Talker}

The talker, a codec language model initialized from a pretrained TTS model, outputs frames of its causal, frozen 12.5 Hz multi-codebook codec.

\textbf{Prefix.} We keep the pretrained voice-cloning layout without text, with role and control tokens followed by the speaker embedding and codec tokens of the enrollment.

\textbf{Per-frame input.} The input used to predict output frame $k$ is
\begin{equation}
\begin{aligned}
z_k={}&\sum_{q}E_q(\hat a_{k-1,q})+\mathrm{Emb}(u_k)+P_{\mathrm{t}}(h^{\mathrm{txt}}_{u_k})\\
&+P_{\mathrm{f}}(F_k)+P_{\mathrm{m}}\Bigl(\sum_{q}E_q(m_{k,q})\Bigr),
\end{aligned}
\end{equation}
with $E_q$ the embedding of codebook $q$, $\hat a_{k-1}$ the previous output frame, $m_k$ the mixture codec tokens, and $u_k$ the text token of frame $k$. $P_{\mathrm{t}}$ is omitted for the padding token. The added projections $P$ are initialized to zero so that the new conditioning paths initially contribute zero.

\textbf{Text queue and loss.} Text tokens generated for chunk $c$ join a first-in-first-out (FIFO) queue at frame $cC$, when the chunk has fully arrived; one token leaves per frame, and an empty queue yields the padding token. The talker predicts the first codebook and its MTP module predicts the remaining codebooks. The loss $\mathcal{L}_{\mathrm{tts}}$ is the cross-entropy over all codebooks, with the codec tokens of the clean target speech as targets.

\subsection{Training strategy}

\textbf{Chunk sampling.} In every stage and at every step, each GPU draws one chunk size uniformly from the six streaming sizes and offline. The model has no explicit chunk-size input. As in dynamic chunk training for streaming ASR~\cite{yao2021wenet}, a single model thus serves every chunk size.

\textbf{Stages.} Stage 1 trains the thinker with $\mathcal{L}_{\mathrm{asr}}$. Stage 2 freezes the thinker and trains the talker with $\mathcal{L}_{\mathrm{tts}}$. To expose the talker to recognition errors, each item uses no text with probability 0.1, and the thinker's teacher-forced predictions or the ground-truth transcript with probability 0.45 each. Mixing predicted and reference inputs in this way follows the idea of scheduled sampling~\cite{bengio2015scheduled}. Stage 3 trains both jointly with $\mathcal{L}_{\mathrm{tts}}+0.5\,\mathcal{L}_{\mathrm{asr}}$.

\subsection{Incremental inference}

Enrollment is processed once and retained in the encoder and LLM caches. Once a chunk and its $L$ lookahead frames have arrived, the thinker encodes the new audio tokens together with the lookahead and generates text until $\langle\mathrm{eoc}\rangle$; its features and text are then passed to the talker. Only the keys and values of the chunk enter the cache, and the lookahead frames are encoded again as part of the next chunk.

The talker then emits $C$ codec frames, or fewer for the final partial chunk, and the codec encoder and decoder run incrementally with cached states. Each chunk is thus recognized before its speech is generated, without requiring the transcript of future chunks.

\begin{table*}[t]
  \caption{Ablations. \cmark\ marks a used input or stage and \xmark\ a removed one. Variants without $F_k$ or $u_k$ are retrained without that input; w/o S3: stage-3 joint fine-tuning is skipped and the final stage-2 checkpoint is used. dWER at 80 ms, 560 ms, and offline (Off.); other metrics at 560 ms. Best results are in bold.}
  \label{tab:abl}
  \centering
  \footnotesize
  \setlength{\tabcolsep}{4pt}
  \begin{tabular}{ccccccccccccc}
    \toprule
    \multirow{2}{*}{$F_k$} & \multirow{2}{*}{$u_k$} & \multirow{2}{*}{S3} & \multicolumn{3}{c}{\textbf{dWER} (\%) $\downarrow$} & \multicolumn{3}{c}{\textbf{DNSMOS} $\uparrow$} & \multirow{2}{*}{\textbf{NISQA} $\uparrow$} & \multirow{2}{*}{\textbf{SpeechBERT} $\uparrow$} & \multicolumn{2}{c}{\textbf{SIM} $\uparrow$} \\
    \cmidrule(lr){4-6}\cmidrule(lr){7-9}\cmidrule(lr){12-13}
    & & & 80 & 560 & Off. & SIG & BAK & OVL & & & WavLM & WeSpeaker \\
    \midrule
    \xmark & \cmark & \cmark & 52.2 & 17.3 & 6.5 & 3.608 & 4.071 & 3.316 & 4.107 & 0.863 & 0.963 & 0.854  \\
    \cmark & \xmark & \cmark & \textbf{22.3} & 6.8 & 5.6 & 3.615 & 4.081 & 3.328 & 4.130 & 0.917 & \textbf{0.972} & 0.874  \\
    \cmark & \cmark & \xmark & 31.3 & 11.8 & 4.9 & \textbf{3.618} & \textbf{4.087} & \textbf{3.334} & \textbf{4.173} & 0.891 & 0.967 & 0.863  \\
    \cmark & \cmark & \cmark & 22.6 & \textbf{6.5} & \textbf{4.0} & 3.614 & 4.081 & 3.327 & 4.130 & \textbf{0.918} & \textbf{0.972} & \textbf{0.875}  \\
    \bottomrule
  \end{tabular}
\end{table*}

\begin{table*}[t]
  \caption{Lookahead at equal chunk size. Each pair runs the same model without lookahead ($L{=}0$) and with lookahead ($L{>}0$); $(C,L)$ gives the new and lookahead frames per chunk. Bold marks the better result of each pair.}
  \label{tab:look}
  \centering
  \footnotesize
  \setlength{\tabcolsep}{3.5pt}
  \begin{tabular}{ccccccccccc}
    \toprule
    \multirow{2}{*}{\textbf{Chunk Size}} & \multirow{2}{*}{$(C,L)$} & \multicolumn{3}{c}{\textbf{DNSMOS} $\uparrow$} & \multirow{2}{*}{\textbf{NISQA} $\uparrow$} & \multirow{2}{*}{\textbf{SpeechBERT} $\uparrow$} & \multirow{2}{*}{\textbf{dWER} (\%) $\downarrow$} & \multirow{2}{*}{\textbf{WER} (\%) $\downarrow$} & \multicolumn{2}{c}{\textbf{SIM} $\uparrow$} \\
    \cmidrule(lr){3-5}\cmidrule(lr){10-11}
    & & SIG & BAK & OVL & & & & & WavLM & WeSpeaker \\
    \midrule
    \multirow{2}{*}{160 ms} & $(2,0)$ & 3.606 & 4.069 & 3.315 & 4.100 & 0.884 & 14.7 & 16.9 & 0.968 & 0.866  \\
      & $(1,1)$ & \textbf{3.610} & \textbf{4.074} & \textbf{3.320} & \textbf{4.123} & \textbf{0.905} & \textbf{9.5} & \textbf{12.0} & \textbf{0.971} & \textbf{0.871}  \\
    \midrule
    \multirow{2}{*}{400 ms} & $(5,0)$ & 3.612 & 4.077 & 3.323 & 4.123 & 0.906 & 9.3 & 11.8 & 0.971 & 0.872  \\
      & $(3,2)$ & \textbf{3.615} & \textbf{4.080} & \textbf{3.327} & \textbf{4.127} & \textbf{0.916} & \textbf{7.0} & \textbf{9.8} & \textbf{0.972} & \textbf{0.874}  \\
    \midrule
    \multirow{2}{*}{560 ms} & $(7,0)$ & 3.612 & 4.079 & 3.325 & 4.128 & 0.911 & 7.8 & 10.4 & 0.971 & 0.873  \\
      & $(5,2)$ & \textbf{3.614} & \textbf{4.081} & \textbf{3.327} & \textbf{4.130} & \textbf{0.918} & \textbf{6.5} & \textbf{9.1} & \textbf{0.972} & \textbf{0.875}  \\
    \midrule
    \multirow{2}{*}{800 ms} & $(10,0)$ & 3.613 & \textbf{4.081} & \textbf{3.327} & 4.131 & 0.916 & 7.0 & 9.6 & \textbf{0.972} & \textbf{0.874}  \\
      & $(8,2)$ & \textbf{3.614} & \textbf{4.081} & \textbf{3.327} & \textbf{4.139} & \textbf{0.920} & \textbf{5.8} & \textbf{8.6} & \textbf{0.972} & \textbf{0.874}  \\
    \midrule
    \multirow{2}{*}{2000 ms} & $(25,0)$ & \textbf{3.615} & \textbf{4.084} & \textbf{3.330} & 4.137 & 0.924 & 5.0 & 7.8 & \textbf{0.972} & 0.875  \\
      & $(23,2)$ & \textbf{3.615} & 4.081 & 3.328 & \textbf{4.141} & \textbf{0.925} & \textbf{4.5} & \textbf{7.3} & \textbf{0.972} & \textbf{0.876}  \\
    \bottomrule
  \end{tabular}
\end{table*}

\begin{figure*}[t]
  \centering
  \includegraphics[width=\textwidth]{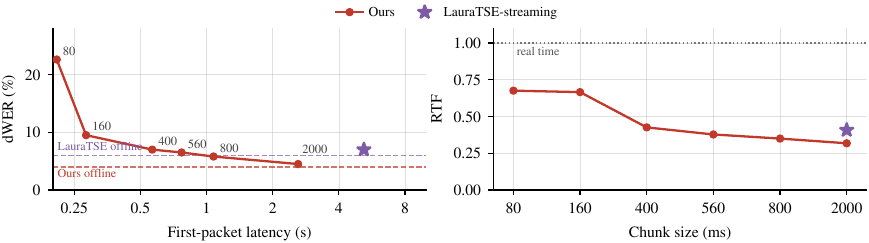}
  \caption{Streaming runtime on an A800. Left: dWER vs.\ mean first-packet latency, with points labeled by chunk size in ms and offline results as dashed lines. Right: RTF vs.\ chunk size. LauraTSE-streaming uses 2-s steps and a 4-s first input.}
  \label{fig:rtf}
\end{figure*}

\section{Experiments}

\subsection{Experimental setup}\label{sec:metrics}

\textbf{Implementation details.} Qwen3-ASR-0.6B~\cite{shi2026qwen3asr} and Qwen3-TTS-12Hz-0.6B-Base~\cite{hu2026qwen3tts} initialize the thinker and talker; the codec has 16 codebooks. Training mixtures are generated on the fly from LibriSpeech-460~\cite{panayotov2015librispeech} and the LibriTTS~\cite{zen2019libritts} training subsets following the LibriMix recipe~\cite{cosentino2020librimix}, with source loudness from $U(-33,-25)$ LUFS. The enrollment is the first 5 s of another utterance of the target speaker from the same corpus. Stages 1, 2 and 3 run for 20 k, 30 k and 10 k steps. The learning rate is $2\times10^{-4}$ for the new projections and $2\times10^{-5}$ otherwise, and $5\times10^{-6}$ for the thinker in stage 3. We use AdamW with $\beta=(0.9,0.98)$ and a weight decay of 0.01, gradient-norm clipping at 1.0, and bf16 mixed precision on four NVIDIA A800 GPUs. The learning rate warms up linearly over 1 k steps in stage 1 and 500 steps in stages 2 and 3 and then follows a cosine decay to 5\% of its peak in stage 1 and 10\% in stages 2 and 3. Batches are formed by total padded duration, with up to 600 s of mixture audio per GPU in stage 1 and 300 s in stages 2 and 3. At inference, the thinker's text and the talker's codec tokens, from the first codebook and from the MTP module, are all decoded greedily.

\textbf{Data and baselines.} We test on the Libri2Mix~\cite{cosentino2020librimix} clean min-mode mixtures released with LauraTSE~\cite{tang2025lauratse}, using target s1 and the released auxiliary utterance as enrollment. We evaluate the public checkpoints of LauraTSE, TSELM-L, SoloSpeech, and WeSep on the same inputs. SoloSpeech uses its official inference settings, with 200 diffusion steps and the best of four candidates selected by speaker similarity to the enrollment. WeSep was trained on mixtures of VoxCeleb1~\cite{nagrani2017voxceleb}. LauraTSE-streaming is the unmodified official streaming mode, with 2-s steps and a 4-s first input.

\textbf{Metrics.} We report intelligibility, perceptual quality, and speaker similarity. Whisper-large-v3~\cite{radford2023whisper} transcribes the output and the clean target with English text normalization. Differential word error rate (dWER) compares the two transcripts; word error rate (WER) compares the output transcript with the source transcript truncated to the mixture interval. DNSMOS P.835~\cite{reddy2022dnsmos} provides SIG, BAK, and OVL scores; NISQA~\cite{mittag2021nisqa} adds a further quality estimate. SpeechBERTScore~\cite{saeki2024speechbert} uses HuBERT-base~\cite{hsu2021hubert} features, following LauraTSE. Speaker similarity (SIM) uses WavLM~\cite{chen2022wavlm} and WeSpeaker~\cite{wang2023wespeaker}.

\subsection{Comparison}

\textbf{Intelligibility at matched chunk sizes.} Our WER is lower than that of StarTSE at all six chunk sizes in Table~\ref{tab:main}, by 17\% relative at 80 ms and by 26--48\% from 160 ms upward, for example 9.1\% against 13.8\% at 560 ms. SpeechBERT is higher at every chunk size, most clearly at 80 ms, where it reaches 0.852 vs.\ 0.692. At 2000 ms, our dWER of 4.5\% is lower than the 7.0\% of LauraTSE-streaming and already below the 6.0\% of offline LauraTSE. Offline, our dWER of 4.0\% and WER of 6.7\% are the lowest of all systems, including WeSep.

Across chunk sizes, our SpeechBERT exceeds that of StarTSE by 0.036 to 0.160. Our dWER falls most steeply from 80 to 160 ms, from 22.6\% to 9.5\%, where the chunk gains one lookahead frame, as analyzed in Section~\ref{sec:look}, and decreases only slowly beyond 400 ms. Already at 160 ms it is below the 16.3\% of offline TSELM-L. At 400 ms it equals the 7.0\% of LauraTSE-streaming at 2000 ms, and at 800 ms our dWER of 5.8\% is below the 6.0\% of offline LauraTSE. Speaker similarity follows the same pattern. From 160 ms upward, our WeSpeaker SIM of 0.871 to 0.876 and WavLM SIM of 0.971 to 0.972 are on par with those of offline LauraTSE, 0.874 and 0.973.

\textbf{Comparison with preference optimization.} Peng et al.~\cite{peng2026dpo} report results at 560 ms only, where preference optimization brings their WER to 12.3\%. At the same chunk size, our WER of 9.1\% is 26\% lower, without any preference optimization, and already at 160 ms our WER of 12.0\% is below theirs at 560 ms. Our model also achieves higher perceptual quality and speaker similarity at 560 ms, with SIG, BAK and OVL of 3.614, 4.081 and 3.327 against 3.491, 3.837 and 3.122, and WavLM and WeSpeaker SIM of 0.972 and 0.875 against 0.965 and 0.853. Preference optimization refines the outputs of a trained generator, whereas our gains come from how the generator is conditioned, so the two approaches could be combined.

\textbf{Perceptual quality across chunk sizes.} Shrinking the chunk from 2000 ms to 80 ms lowers our OVL by only 0.020, from 3.328 to 3.308, and NISQA by 0.061, whereas StarTSE loses 1.367 OVL and 2.694 NISQA over the same range. Even at 80 ms, our OVL is within 0.012 of offline LauraTSE and above that of every other reproduced system; from 400 ms upward it exceeds all of them. Speaker similarity is similarly stable. Our WeSpeaker SIM falls from 0.876 to 0.858, whereas that of StarTSE falls from 0.863 to 0.738. A shorter chunk thus mainly limits what the thinker recognizes and much less how the talker sounds. The talker generates every frame conditioned on all previous output frames and its pretrained speech prior, so the chunk size changes when content becomes available rather than how each frame is synthesized. LauraTSE-streaming keeps a slightly higher NISQA at 2000 ms, but only after 4 s of input, delaying its first packet, as Figure~\ref{fig:rtf} shows.

\textbf{Comparison with SoloSpeech.} Offline SoloSpeech has the highest NISQA of all systems, 4.401, and a WavLM SIM of 0.976 and WeSpeaker SIM of 0.934, above ours and below only those of WeSep. Its intelligibility is lower, with a dWER of 6.8\% and a WER of 9.4\%. Our model reaches a lower dWER and WER from 560 ms upward while running in streaming mode, and offline its dWER of 4.0\% is 41\% lower relative to SoloSpeech. Our DNSMOS OVL is also higher at every chunk size, 3.308 to 3.330 against 3.290. SoloSpeech generates speech in a continuous latent space with an iterative diffusion sampler and a corrector, which favors timbre and naturalness, whereas our talker conditions every frame on recognized content and target-aware semantic features, which favors intelligibility.

\subsection{Semantic conditioning and training}\label{sec:abl}

\textbf{Component ablations.} Table~\ref{tab:abl} removes one conditioning input at a time, with the change applied in training and inference. Removing $u_k$ feeds padding tokens without hidden states.

The text track $u_k$ passes the recognized text and the thinker's predictive state to the talker, and it matters once the transcript is complete. Without it, dWER is essentially unchanged for short and medium chunks, 22.3\% against 22.6\% at 80 ms and 6.8\% against 6.5\% at 560 ms, where each chunk adds little text, but rises from 4.0\% to 5.6\% offline, where the transcript is most accurate and resolves lexical content that $F_k$ leaves ambiguous. Perceptual quality and SIM are unchanged.

Removing $F_k$ is by far the most damaging change. dWER rises from 6.5\% to 17.3\% at 560 ms, from 22.6\% to 52.2\% at 80 ms, and from 4.0\% to 6.5\% offline, and SpeechBERT falls from 0.918 to 0.863 and WeSpeaker SIM from 0.875 to 0.854, while DNSMOS and NISQA change little. The talker thus still produces natural speech from text and mixture codec tokens but recovers much less of what the target said, so $F_k$ supplies the target's content and perceptual quality comes mainly from the talker itself. The loss grows as the chunk shrinks, from 2.5 percentage points offline to 10.8 at 560 ms and 29.6 at 80 ms, because the recognized text is least reliable for short chunks and the features must supply the missing content.

\textbf{Training stages.} Row 3 of Table~\ref{tab:abl} evaluates the full system before stage 3. Joint training lowers dWER from 31.3\% to 22.6\% at 80 ms, from 11.8\% to 6.5\% at 560 ms, and from 4.9\% to 4.0\% offline, and raises SpeechBERT from 0.891 to 0.918 and WeSpeaker SIM from 0.863 to 0.875, while DNSMOS and NISQA stay close. Joint training lets the talker loss shape the semantic features that the talker reads; the gain is largest for short chunks, where these features matter most.

\textbf{Full system.} With both inputs and joint training, the full system has the lowest dWER at 560 ms and offline and the highest SpeechBERT and SIM, and its DNSMOS and NISQA are on par with the other variants. The two inputs are complementary. $F_k$ carries the target's content at every chunk size and is indispensable for short chunks, and $u_k$ refines it once enough context has been recognized. Joint training then adapts the features to what the talker needs.

\subsection{Lookahead}\label{sec:look}

Table~\ref{tab:look} runs the model of Table~\ref{tab:main} at the same chunk sizes without lookahead, so that all frames of a chunk are new. Lookahead mainly improves intelligibility. dWER falls at every chunk size, and WER and SpeechBERT follow, while DNSMOS, NISQA and SIM change by at most 0.023. The gain is largest for short chunks. At 160 ms, a single lookahead frame lowers dWER by 35\% relative, from 14.7\% to 9.5\%, and raises SpeechBERT from 0.884 to 0.905. With two lookahead frames, dWER falls by 25\% at 400 ms, from 9.3\% to 7.0\%, by 17\% at 560 ms and 800 ms, from 7.8\% to 6.5\% and from 7.0\% to 5.8\%, and by 10\% at 2000 ms, from 5.0\% to 4.5\%. A short chunk holds little acoustic context, and speech near its end is only partly observed when the chunk is transcribed. Lookahead lets the thinker see the following frames before it commits to the chunk's text, which supplies this missing future context while the latency stays that of the chunk. As the chunk grows, less of its speech lies near the boundary, and the lookahead adds less.

\begin{table}[t]
  \caption{WER (\%) of the text recognized by the thinker and of the speech generated by the talker, transcribed by Whisper-large-v3. The first two columns are scored against the ground-truth transcript, and the last column against the thinker's text.}
  \label{tab:split}
  \centering
  \footnotesize
  \setlength{\tabcolsep}{4pt}
  \begin{tabular}{cccc}
    \toprule
    \multirow{2}{*}{\textbf{Chunk Size}} & \multicolumn{2}{c}{\textbf{Ground-truth reference}} & \textbf{Thinker-text reference} \\
    \cmidrule(lr){2-3}\cmidrule(lr){4-4}
    & Thinker & Talker & Talker \\
    \midrule
    80 ms & 21.5 & 24.8 & 35.7  \\
    160 ms & 13.2 & 12.0 & 18.5  \\
    400 ms & 8.1 & 9.8 & 11.9  \\
    560 ms & 7.4 & 9.1 & 10.5  \\
    800 ms & 6.5 & 8.6 & 9.3  \\
    2000 ms & 5.6 & 7.3 & 7.4  \\
    offline & 4.9 & 6.7 & 6.4  \\
    \bottomrule
  \end{tabular}
\end{table}

\subsection{Analysis of TS-ASR}

Table~\ref{tab:split} separates the errors made by the thinker from those added by the talker. Against the ground-truth transcript, the thinker's text is scored directly, while the talker's speech is first transcribed by Whisper; the talker's WER is the WER of Table~\ref{tab:main}. The thinker's WER falls from 21.5\% at 80 ms to 4.9\% offline, and the talker's WER follows it closely, from 24.8\% to 6.7\%. From 400 ms upward the talker's WER exceeds the thinker's by only 1.7 to 2.1 percentage points. The gain from longer chunks therefore comes from recognition, while the talker reproduces the recognized content with a small and nearly constant additional error.

The talker does not simply read out the recognized text. At 160 ms its WER of 12.0\% is even below the thinker's 13.2\%. For short chunks, the talker's speech also departs more from the thinker's text than from the ground truth, with a WER of 18.5\% against the thinker's text and 12.0\% against the ground truth at 160 ms, and of 35.7\% and 24.8\% at 80 ms. The talker thus recovers content that the text track has not yet delivered or has gotten wrong, from $F_k$ and the mixture codec tokens. For long chunks and offline, the two WERs of the talker are about equal, as the recognized text is then reliable and the talker follows it.

\subsection{Streaming runtime}

Figure~\ref{fig:rtf} times our system in streaming mode on a single NVIDIA A800 GPU with batch size 1; LauraTSE-streaming runs its official code likewise. RTF is total processing time divided by input duration, including enrollment processing, feature extraction, recognition, generation, and codec encoding and decoding. First-packet latency includes waiting for the first chunk and the computation needed to produce playable speech.

All settings run faster than real time, with RTF from 0.318 at 2000 ms to 0.676 at 80 ms. At 80 ms, the first packet arrives after 0.208 s on average, 80 ms for the first chunk and 0.128 s for processing. LauraTSE-streaming waits for 4 s of input, so its first packet arrives 2.592 s later than ours at 2000 ms.

\section{Conclusion}

We proposed a streaming generative TSE framework in which a chunk-wise TS-ASR model passes its text and target-aware semantic features to a codec language model. A single model supports six streaming chunk sizes from 80 ms to 2 s and offline operation. On Libri2Mix, it achieves better intelligibility than prior streaming generative TSE models at every chunk size, and its perceptual quality changes little as the chunk shrinks from 2 s to 80 ms. Ablations show that the target-aware semantic features are essential, especially for short chunks. On a single GPU, the system achieves low first-packet latency and runs faster than real time at every chunk size.

\bibliographystyle{IEEEtran}
\bibliography{refs}

\end{document}